\documentclass[10pt,journal]{IEEEtran}

\usepackage{amsmath,graphics,amssymb,epsfig,color,cite,bm}
\usepackage{float}
\usepackage[caption=false,font=footnotesize]{subfig}

\newcommand{\argmax}{\operatornamewithlimits{argmax}}

\begin{document}
    \title{Jamming Prediction-Aided MAP Detection \\ for Anti-Jamming OFDM Systems}

    \author{Jaewon~Yun, Jaehong~Jo, Yujin~Kang, and Yo-Seb~Jeon
        \thanks{The authors are with the Department of Electrical Engineering, Pohang University of Science and Technology (POSTECH), Pohang, Gyeongbuk 37673, Republic of Korea (e-mail: jaewon.yun@postech.ac.kr; jaehongjo@postech.ac.kr; yujinkang@postech.ac.kr; yoseb.jeon@postech.ac.kr).}
    }
    \vspace{-2mm}

    \maketitle
    \vspace{-12mm}

    \begin{abstract}
        This letter presents a jamming prediction-aided maximum a posteriori (MAP) detection framework for an anti-jamming OFDM system.
        The proposed framework adopts a vision transformer to predict the jamming probabilities of the upcoming window from the past jamming position estimates of the baseline maximum likelihood detection (MLD).
        The predicted probabilities are then incorporated as prior information into the MAP detector, which combines them with the likelihood of the received signal to improve the jamming position estimation and, consequently, the data symbol recovery.
        To mitigate performance degradation caused by an erroneous prior, the framework also introduces a reliability gate that evaluates the prediction quality at each OFDM symbol and activates the MAP detection only when the prediction is deemed sufficiently reliable.
        Simulation results demonstrate that the framework outperforms the baseline MLD in terms of bit error rate under trained jamming patterns and remains robust to dynamic pattern changes.
    \end{abstract}

    \begin{IEEEkeywords}
        Anti-jamming OFDM, jamming prediction, MAP detection, reliability gating.
    \end{IEEEkeywords}

    \section{Introduction}\label{Sec:Intro}

    Orthogonal frequency-division multiplexing (OFDM) systems, as adopted in the 3GPP standards, are vulnerable to jamming attacks that corrupt a subset of subcarriers \cite{Survey2}.
    These standards provide general mechanisms that can alleviate jamming, such as link adaptation and frequency hopping \cite{TS38214}, yet their recent study left the further enhancement of jamming resistance unaddressed \cite{TR33809}.
    Indeed, such jamming can severely reduce the throughput of a 5G network \cite{Skokowski2024}, and the robustness obtained by lowering the rate or by spreading the symbols comes at the cost of the spectral efficiency \cite{Survey2}.
    To enhance the jamming robustness while preserving the spectral efficiency, a spreading-based anti-jamming modulation scheme was recently proposed in \cite{TWC}.
    This modulation maps the information bits to higher-order quadrature amplitude modulation (QAM) symbols and transforms the resulting symbol vector into a higher-dimensional modulated vector through a spreading matrix.
    As a result, every data symbol is conveyed over multiple subcarriers and can be recovered from the unjammed subcarriers even when some subcarriers are heavily jammed.
    In \cite{TWC}, a maximum likelihood detection (MLD) method was also developed, which jointly estimates data symbols and jamming positions without any knowledge of jamming parameters, achieving superior performance to the existing anti-jamming OFDM schemes in terms of both the bit error rate (BER) and the effective throughput.
    However, this method relies solely on the current received signal, leaving the temporal structure inherent in the jamming pattern unexploited.

    In practice, jamming attacks often exhibit specific temporal patterns to improve their effectiveness under limited resources \cite{Survey2}.
    Examples include partial-band jamming that remains stationary, sweep jamming that moves across the subcarriers, and its oscillating variants that periodically reverse their direction.
    Under such patterns, the jamming history is informative of upcoming jamming positions.
    Motivated by this predictability, learning-based methods have been studied to forecast upcoming jamming positions from past jamming observations \cite{JamPred} and to select the channels that avoid the predicted jamming \cite{RNN}.
    However, such avoidance requires adapting the transmitter and suffers when the prediction is wrong, whereas a detector can exploit the prediction together with the current received signal and discard it when it becomes unreliable, for example upon a change in the jamming pattern.
    Despite this potential, jamming prediction has not yet been exploited in the design of detectors for anti-jamming OFDM schemes.

    In this letter, we propose a jamming prediction-aided maximum a posteriori (MAP) detection framework for an anti-jamming OFDM system.
    To the best of our knowledge, this is the first work to explicitly exploit jamming prediction in detector design.
    In the proposed framework, to exploit the temporal structure of jamming, we adopt a vision transformer (ViT) \cite{ViT} that predicts the jamming probabilities of the subcarriers in the upcoming window from past jamming positions estimated by the MLD method in \cite{TWC}.
    We then develop the prediction-aided MAP detection that incorporates the predicted probabilities as prior information and efficiently combines them with the likelihood of the current received signal.
    Furthermore, to mitigate performance degradation caused by an erroneous prior, we design a reliability gate that evaluates the prediction quality and adaptively selects the detector at each OFDM symbol.
    Simulations show that the framework outperforms the prior-free MLD in terms of BER under trained jamming patterns, while reverting to the MLD whenever the prediction is deemed unreliable, thereby maintaining robust performance even under dynamic changes in the jamming pattern.

    \section{System Model and Baseline Detector}\label{Sec:System}

    \subsection{OFDM with Anti-Jamming Modulation}
    Consider an OFDM system in which a legitimate transmitter-receiver pair communicates in the presence of a jammer.
    To enhance the jamming robustness, we employ the spreading-based anti-jamming modulation scheme of \cite{TWC}.
    
    At the transmitter, the information bits of each OFDM symbol, which consists of $K$ subcarriers, are divided into $G=K/N$ blocks of $p$ bits, and each block $g$ is modulated into an $N$-dimensional modulated vector.
    Specifically, the $p$ bits are mapped to $S = p/\log_2 M$ QAM symbols, and the resulting symbol vector is $\mathbf{s}_g \in \mathcal{X}_M^S$, where $\mathcal{X}_M$ is the normalized $M$-QAM constellation with $\mathbb{E}[\|\mathbf{s}_g\|^2]=S$.
    The modulated vector is then obtained as $\mathbf{x}_g = \mathbf{U}\mathbf{s}_g$, where the fixed $N \times S$ ($N>S$) spreading matrix $\mathbf{U}$ collects the first $S$ columns of a predetermined random unitary matrix scaled by $\sqrt{N/S}$, so that $\mathbb{E}[\|\mathbf{x}_g\|^2]=N$.
    Every QAM symbol is thereby conveyed over all $N$ subcarriers for spreading and frequency-diversity gains.
    This also ensures error-floor-free recovery of $\mathbf{s}_g$ under the solvability condition that at least $S$ subcarriers remain unjammed \cite{TWC}.
    A frequency interleaver maps the entries of the $G$ modulated vectors onto the $K$ subcarriers with a spacing of $K/N$ subcarriers, which limits the number of jammed subcarriers per block, mitigating burst errors.

    At the receiver, after deinterleaving, the received signal of each block $g$ is
    \begin{align}\label{eq:model}
        \mathbf{y}_g=\mathbf{H}_g\mathbf{U}\mathbf{s}_g+\mathrm{diag}(\mathbf{c}_g)\,\mathbf{z}_g+\mathbf{w}_g,
    \end{align}
    where $\mathbf{H}_g=\mathrm{diag}(h_{g,1},\dots,h_{g,N})$ is the channel matrix, $\mathbf{c}_g\in\{0,1\}^N$ is the jamming position vector with $J=\|\mathbf{c}_g\|_0$ jammed subcarriers, $\mathbf{z}_g\sim\mathcal{CN}(\mathbf{0},\sigma_z^2\mathbf{I})$ is the jamming symbol vector, and $\mathbf{w}_g\sim\mathcal{CN}(\mathbf{0},\sigma_w^2\mathbf{I})$ is the noise vector.
    The channel matrix $\mathbf{H}_g$ and the noise variance $\sigma_w^2$ are assumed known, while the jamming parameters $\mathbf{c}_g$ and the jamming variance $\sigma_z^2$ are unknown.
    Given $(\mathbf{s}_g,\mathbf{c}_g)$, the entries of $\mathbf{y}_g$ are independent, so the exact log-likelihood is, up to a constant,
    \begin{align}\label{eq:llh}
        &\ln p(\mathbf{y}_g\mid\mathbf{s}_g,\mathbf{c}_g)\nonumber\\
        &= -\sum_{i=1}^{N}\Big[\ln\big(c_{g,i}\sigma_z^2+\sigma_w^2\big)
        +\frac{|y_{g,i}-h_{g,i}\mathbf{u}_i^{\sf H}\mathbf{s}_g|^2}{c_{g,i}\sigma_z^2+\sigma_w^2}\Big],
    \end{align}
    where $\mathbf{u}_i^{\sf H}$ is the $i$-th row of $\mathbf{U}$.

    \subsection{Baseline: Maximum Likelihood Detection (MLD)}
    Under the assumption of a uniform prior on $\mathbf{c}_g$ and a known jamming variance $\sigma_z^2$, the optimal MLD method was developed in \cite{TWC}, which recovers $\mathbf{s}_g$ by maximizing \eqref{eq:llh} jointly over $(\mathbf{s}_g,\mathbf{c}_g)$.
    To avoid searching all $2^N$ possible $\mathbf{c}_g$, the residual error vector $\mathbf{e}(\mathbf{s}_g)=\mathbf{y}_g-\mathbf{H}_g\mathbf{U}\mathbf{s}_g$ of a candidate $\mathbf{s}_g$ is introduced, with entries $e_i(\mathbf{s}_g)=y_{g,i}-h_{g,i}\mathbf{u}_i^{\sf H}\mathbf{s}_g$.
    For fixed $(\mathbf{s}_g,J)$, the optimal jamming positions (i.e., $\{i:c_{g,i}=1\}$) consist of the $J$ subcarriers with the largest residual energies $|e_i(\mathbf{s}_g)|^2$ by the rearrangement inequality, so the search reduces to one over $J\in\{0,\dots,N\}$.
    Substituting these positions into \eqref{eq:llh} yields, up to a constant, the log-domain profile likelihood of \cite{TWC},
    \begin{align}\label{eq:mld}
        \mathcal{L}(\mathbf{s}_g,J;\sigma_z^2 )&=
        -\frac{\|\mathbf{e}(\mathbf{s}_g)\|^2}{\sigma_w^2}
        -J\ln\Big(1+\frac{\sigma_z^2}{\sigma_w^2}\Big)\nonumber\\
        &+\sum_{j=1}^{J}{\sf sort}_j\Big\{|e_i(\mathbf{s}_g)|^2\Big(\frac{1}{\sigma_w^2}-\frac{1}{\sigma_z^2+\sigma_w^2}\Big)\Big\},
    \end{align}
    where ${\sf sort}_j\{a_i\}$ denotes the $j$-th largest of $\{a_i\}$, and the optimal MLD maximizes $\mathcal{L}(\mathbf{s}_g,J;\sigma_z^2)$ over $(\mathbf{s}_g,J)$.
    The weight inside the sorted metric is common to all subcarriers, so the ordering is that of the residual energies.

    Since the jamming variance $\sigma_z^2$ is unknown in practice, an {\em approximate} MLD method was also studied in \cite{TWC}, which replaces $\sigma_z^2$ with its conditional estimate for each hypothesis $(\mathbf{s}_g,J)$.
    The conditional estimate for $\sigma_z^2$ is given by
    \begin{align}\label{eq:plugin}
        \hat\sigma_z^2(\mathbf{s}_g,J)=\begin{cases}
            \max\!\Big(\dfrac{\|\mathbf{e}(\mathbf{s}_g)\|^2-N\sigma_w^2}{J},\,0\Big), & J>0,\\[2pt]
            0, & J=0,
        \end{cases}
    \end{align}
    derived by equating $\|\mathbf{e}(\mathbf{s}_g)\|^2$ to its expectation $J\sigma_z^2+N\sigma_w^2$.
    Then the approximate MLD method maximizes the approximate profile likelihood $\tilde{\mathcal{L}}(\mathbf{s}_g,J)\triangleq{\mathcal{L}}(\mathbf{s}_g,J;\hat\sigma_z^2(\mathbf{s}_g,J))$:
    \begin{align}\label{eq:mlddec}
        (\hat{\mathbf{s}}_g^{\rm MLD},\hat J_g^{\rm MLD})=\argmax_{\mathbf{s}_g,\,J}\;\tilde{\mathcal{L}}(\mathbf{s}_g,J),
    \end{align}
    with $\hat{\mathbf{c}}_g^{\rm MLD}$ the estimated jamming position vector.
    Note that in \cite{TWC}, the obtained $\hat{\mathbf{c}}_g^{\rm MLD}$ is used only for the recovery of $\mathbf{s}_g$ and discarded after the detection of each block.
    This detector serves as both the baseline and the fallback of the proposed framework, and we thus refer to it as the \emph{baseline MLD}.

    \section{Proposed Jamming Prediction-Aided MAP Detection Framework}\label{Sec:Proposed}

    \begin{figure}[t]
        \vspace{-3mm}
        \centering
        \includegraphics[width=0.94\columnwidth]{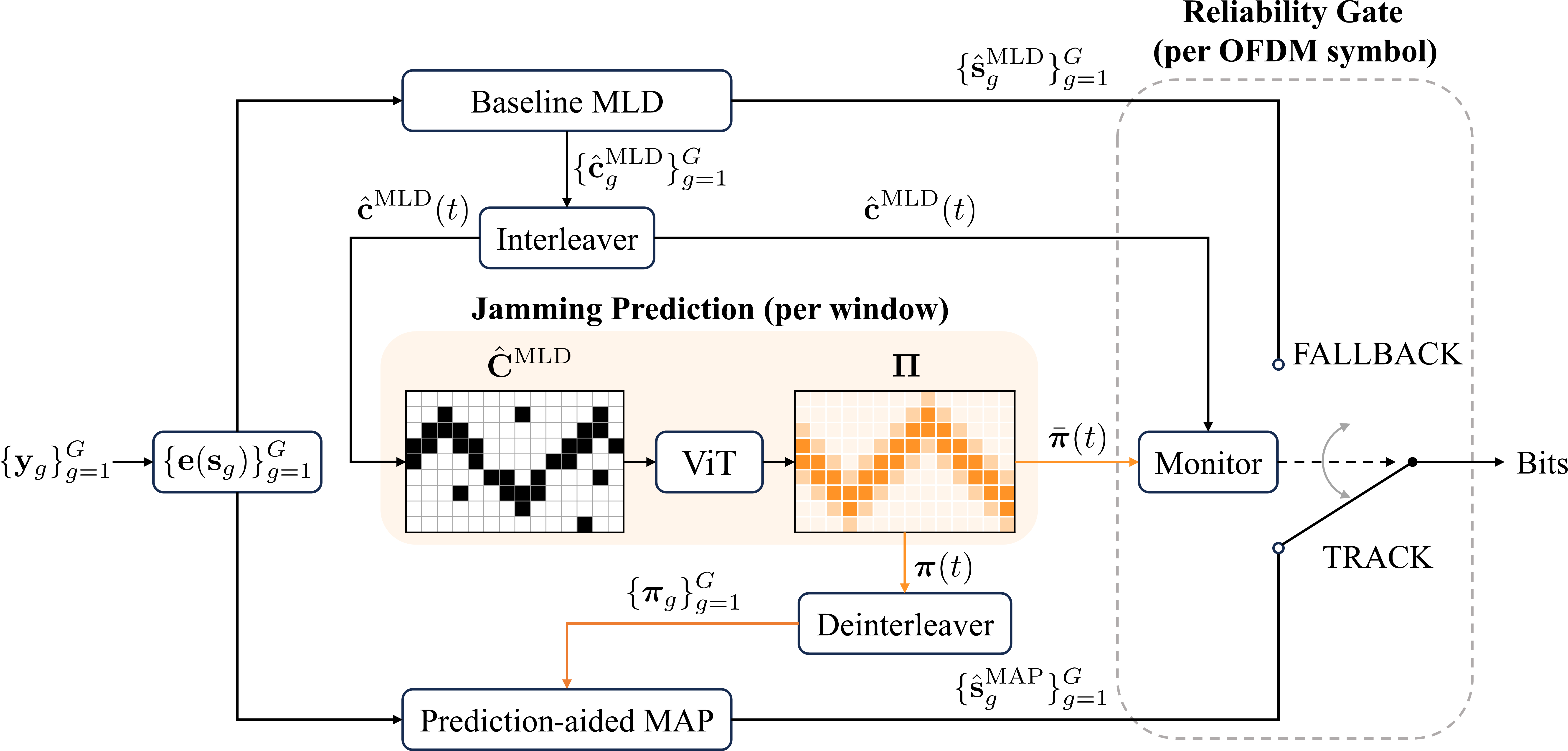}
        \vspace{-3mm}
        \caption{
        Illustration of the proposed jamming prediction-aided MAP detection framework.}
        \label{fig:overview}
        \vspace{-4mm}
    \end{figure}

    In this section, we propose the jamming prediction-aided MAP detection framework illustrated in Fig.~\ref{fig:overview}.
    Our framework adopts a ViT to predict the jamming probabilities of the subcarriers in the upcoming window from past MLD estimates.
    The predicted probabilities are then incorporated as prior information into the MAP detector.
    We further introduce a reliability gate that evaluates the jamming prediction quality and determines whether to employ the MAP detection.

    \subsection{Jamming Prediction}\label{Sec:Predictor}
    To capture the jamming pattern in the time-frequency domain, we divide the time horizon into detection windows of $T_W$ OFDM symbols.
    As illustrated in Fig.~\ref{fig:overview}, for each symbol $t$, the estimated jamming position vectors $\{\hat{\mathbf{c}}_g^{\rm MLD}\}_{g=1}^{G}$ are mapped back to the $K$ subcarriers through the frequency interleaver, yielding the per-symbol jamming position vector $\hat{\mathbf{c}}^{\rm MLD}(t)\in\{0,1\}^{K}$ in the physical subcarrier order.
    Also, at each window boundary, the per-symbol jamming position vectors from the {\em preceding} window are stacked into a history image $\hat{\mathbf{C}}^{\rm MLD}\in\{0,1\}^{K\times T_W}$, where structured jamming appears as contiguous patterns.
    The resulting image is fed into the ViT-based predictor to forecast the jamming probabilities of the subcarriers in the {\em upcoming} window.

    The ViT is trained offline with the entrywise binary cross-entropy loss on synthetic jamming-pattern families to predict the true jamming positions of the upcoming window from the preceding pattern image corrupted by random bit flips that emulate the errors of the MLD estimates.
    The raw probabilities are then calibrated entrywise by Platt scaling \cite{Platt} with a single shared pair, fitted on $1{,}200$ held-out windows, and clipped to $[\varepsilon,1-\varepsilon]$ with $\varepsilon=10^{-3}$, which keeps the prior log-odds finite.

    The calibrated output of the trained ViT is the probability map $\bm{\Pi}\in(0,1)^{K\times T_W}$, whose $t$-th column $\bm{\pi}(t)\in(0,1)^{K}$ collects the probabilities $\pi_k(t)$, each approximating the conditional probability that subcarrier $k$ is jammed in OFDM symbol $t$ given the history.
    As illustrated in Fig.~\ref{fig:overview}, the deinterleaver maps $\bm{\pi}(t)$ onto the $G$ blocks during detection, providing each block $g$ with its prior vector $\bm{\pi}_g\in(0,1)^{N}$.
    In the initial window, with no history available, the receiver runs the baseline alone.
    The ViT forward pass is performed once per window and shared by its $G T_W$ block detections.
    Note that the MAP detection below requires only the calibrated probabilities in $\bm{\Pi}$, so the framework is not restricted to ViTs and accommodates any predictor.

    \subsection{MAP Detection Using Jamming Prior}\label{Sec:MAP}

    Since the prior vector $\bm{\pi}_g$, predicted from the entire history image, already reflects the correlation of the jamming states across subcarriers, we do not model additional correlations in $\mathbf{c}_g$ and approximate its entries as independent Bernoulli$(\pi_{g,i})$ variables, i.e., $P(\mathbf{c}_g)=\prod_{i=1}^{N}\pi_{g,i}^{c_{g,i}}(1-\pi_{g,i})^{1-c_{g,i}}$.
    With the information bits uniform and independent of $\mathbf{c}_g$, Bayes' rule turns \eqref{eq:llh} into the joint MAP problem for recovering $\mathbf{s}_g$:
    \begin{align}\label{eq:map}
        \max_{\mathbf{s}_g,\mathbf{c}_g} F(\mathbf{s}_g,\mathbf{c}_g),\;\; F(\mathbf{s}_g,\mathbf{c}_g)=F_{\rm MLD}(\mathbf{s}_g,\mathbf{c}_g)+\ln P(\mathbf{c}_g),
    \end{align}
    where $F_{\rm MLD}(\mathbf{s}_g,\mathbf{c}_g)=\ln p(\mathbf{y}_g\mid\mathbf{s}_g,\mathbf{c}_g)$ is the objective \eqref{eq:llh} that the optimal MLD maximizes, so that maximizing $F$ is the exact joint MAP under the factorized prior for known $\sigma_z^2$.

    To solve \eqref{eq:map} efficiently, we proceed as in the derivation of \eqref{eq:mld}, first assuming that $\sigma_z^2$ is known and substituting \eqref{eq:llh} and $P(\mathbf{c}_g)$ into $F(\mathbf{s}_g,\mathbf{c}_g)$, which then factors over subcarriers as
    \begin{align}\label{eq:persub}
        F(\mathbf{s}_g,\mathbf{c}_g)=\sum_{i=1}^{N}&\Big[-\ln\big(c_{g,i}\sigma_z^2+\sigma_w^2\big)-\frac{|e_i(\mathbf{s}_g)|^2}{c_{g,i}\sigma_z^2+\sigma_w^2}\nonumber\\
        &+ c_{g,i}\ln\pi_{g,i}+(1-c_{g,i})\ln(1-\pi_{g,i})\Big].
    \end{align}
    Unlike in \eqref{eq:mld}, however, the prior terms differ across subcarriers, so the residual-energy ordering no longer applies.
    To reduce the search over all $2^N$ possible $\mathbf{c}_g$ to one over $J$, we observe that each summand of \eqref{eq:persub} takes one of two values depending on $c_{g,i}$.
    The increment of the $i$-th summand from $c_{g,i}=0$ to $c_{g,i}=1$ is obtained as the common term $-\ln(1+\sigma_z^2/\sigma_w^2)$ plus the per-subcarrier metric
    \begin{align}\label{eq:metric}
        \gamma_i(\mathbf{s}_g;\sigma_z^2)=|e_i(\mathbf{s}_g)|^2\Big(\frac{1}{\sigma_w^2}-\frac{1}{\sigma_z^2+\sigma_w^2}\Big)
        +\ln\frac{\pi_{g,i}}{1-\pi_{g,i}}.
    \end{align}
    The first term of \eqref{eq:metric} is exactly the sorted metric of \eqref{eq:mld}, so the prior enters the sorting as an additive offset.
    {\predisplaypenalty=100
    Summing the $c_{g,i}=0$ values over all subcarriers and the increments over the $J$ jammed ones, with $\sum_i|e_i(\mathbf{s}_g)|^2=\|\mathbf{e}(\mathbf{s}_g)\|^2$, then gives
    \begin{align}\label{eq:expand}
        F(\mathbf{s}_g,\mathbf{c}_g)={}&-N\ln\sigma_w^2-\frac{\|\mathbf{e}(\mathbf{s}_g)\|^2}{\sigma_w^2}
        +\sum_{i=1}^{N}\ln(1-\pi_{g,i})\nonumber\\
        &-J\ln\Big(1+\frac{\sigma_z^2}{\sigma_w^2}\Big)
        +\sum_{i:\,c_{g,i}=1}\gamma_i(\mathbf{s}_g;\sigma_z^2).
    \end{align}}
    In \eqref{eq:expand}, the first three terms do not depend on $\mathbf{c}_g$ and the fourth term depends only on $J$, so the optimal jamming positions for fixed $(\mathbf{s}_g,J)$ again consist of the $J$ subcarriers with the largest metrics given by $\gamma_i(\mathbf{s}_g;\sigma_z^2)$.
    The maximization over $J$ then covers all $2^N$ possible $\mathbf{c}_g$: \emph{once the sorted metric of \eqref{eq:mld} is replaced by $\gamma_i(\mathbf{s}_g;\sigma_z^2)$, maximizing it over $(\mathbf{s}_g,J)$ attains the exact maximum of \eqref{eq:map}.}

    Since $\sigma_z^2$ is unknown in practice, we apply the same substitution as for the baseline MLD, replacing it with the conditional estimate \eqref{eq:plugin} and defining $\tilde{\gamma}_i(\mathbf{s}_g,J)\triangleq\gamma_i(\mathbf{s}_g;\hat\sigma_z^2(\mathbf{s}_g,J))$, which depends on $\mathbf{c}_g$ only through $J$ and thus preserves the per-$J$ structure above.
    For the baseline, this substitution leaves the ordering at that of the residual energies, whereas here the weight on $|e_i(\mathbf{s}_g)|^2$ varies with $J$ while the prior offset does not, so the ordering depends on $J$ as well.
    Consequently, the decision rule of the proposed MAP detector is expressed as
    \begin{align}\label{eq:profileglrt}
        &(\hat{\mathbf{s}}_g^{\rm MAP},\hat J_g^{\rm MAP})\nonumber\\
        &=\argmax_{\mathbf{s}_g,\,J}\;
        -\frac{\|\mathbf{e}(\mathbf{s}_g)\|^2}{\sigma_w^2}
        -J\ln\Big(1+\frac{\hat\sigma_z^2(\mathbf{s}_g,J)}{\sigma_w^2}\Big)\nonumber\\
        &\qquad+\sum_{j=1}^{J}{\sf sort}_j\{\tilde{\gamma}_i(\mathbf{s}_g,J)\},
    \end{align}
    with $\hat{\mathbf{c}}_g^{\rm MAP}$ the estimated jamming position vector.
    As in the known-variance case, \eqref{eq:profileglrt} attains the exact maximum of the plug-in objective, and the \emph{only} change from the baseline MLD in \eqref{eq:mlddec} is the prior log-odds $\ln\frac{\pi_{g,i}}{1-\pi_{g,i}}$ added to its sorted metric.
    Note that if $\pi_{g,i}=\tfrac12$ for all $i$, the log-odds offset vanishes and \eqref{eq:profileglrt} reduces exactly to the baseline MLD in \eqref{eq:mlddec}.

    Although $\tilde{\gamma}_i(\mathbf{s}_g,J)$ requires the top-$J$ subcarriers to be reselected for each $J$, linear-time selection keeps this cost at $\mathcal{O}(N^2)$ per candidate $\mathbf{s}_g$, for a per-block complexity of $\mathcal{O}(M^S(NS+N^2))$, against $\mathcal{O}(M^S(NS+N\log N))$ for the baseline MLD \cite{TWC} and $\mathcal{O}(M^S2^NN)$ for an exhaustive search.
    Moreover, we observe that the computation of the residual error vector $\mathbf{e}(\mathbf{s}_g)$ is necessary for both the baseline MLD \eqref{eq:mlddec} and the proposed detector \eqref{eq:profileglrt}.
    We thus structure the receiver to share this common $\mathcal{O}(M^SNS)$ computation, as illustrated in Fig.~\ref{fig:overview}, for the reliability gate of Sec.~\ref{Sec:Gating}.

    \subsection{Reliability Gating}\label{Sec:Gating}

    When the prediction is accurate, the prior log-odds in \eqref{eq:metric} can correct jamming position errors that the received signal alone fails to resolve, improving data symbol recovery over the baseline MLD in \eqref{eq:mlddec}.
    In contrast, an erroneous prior (e.g., due to a pattern change \cite{SmartJammer} or unseen jamming) biases the jamming position selection through the log-odds offsets in \eqref{eq:metric}, which do not depend on the received signal, whereas the prior-free baseline MLD is unaffected.
    In this subsection, we design a reliability gate to exploit the MAP gain only when the prediction is accurate while limiting the degradation from an erroneous prior.

    Ideally, the gate would evaluate the prediction quality of $\bm{\pi}(t)$ directly against the true jamming position vector $\mathbf{c}(t)\in\{0,1\}^{K}$ of the symbol.
    Since the log-score that $\bm{\pi}(t)$ assigns to $\mathbf{c}(t)$ under the factorized model depends on the jamming rate $\rho$, i.e., the fraction of jammed subcarriers, a rate-only reference must be introduced, yielding the ideal log-likelihood ratio
    \begin{align}\label{eq:llrideal}
        \ell_t^{\star}=\sum_{k=1}^{K}\Big[c_k(t)\ln\frac{\pi_k(t)}{\rho}
        +\big(1-c_k(t)\big)\ln\frac{1-\pi_k(t)}{1-\rho}\Big].
    \end{align}
    As a prediction with $\pi_k(t)=\rho$ for all $k$ yields $\ell_t^{\star}=0$, the score credits only what the prediction adds beyond the rate.

    Since neither $\mathbf{c}(t)$ nor $\rho$ is available at the receiver, we implement \eqref{eq:llrideal} with three replacements.
    First, $\mathbf{c}(t)$ is replaced by its prior-free proxy $\hat{\mathbf{c}}^{\rm MLD}(t)$ of Sec.~\ref{Sec:Predictor}, so that an erroneous prior cannot pass its own test.
    As the history image $\hat{\mathbf{C}}^{\rm MLD}$ is also built from the MLD estimates, the prior affects neither the generation of the prediction nor the evaluation of its quality.
    Second, $\rho$ is replaced by $\hat\rho_t$, which tracks the jamming rate of the MLD estimates through an exponentially weighted average of $\|\hat{\mathbf{c}}^{\rm MLD}(t')\|_0/K$ over past symbols $t'<t$, clipped to $[\varepsilon,1-\varepsilon]$.
    Third, since the MLD estimates carry missed detections and false alarms, $\pi_k(t)$ is moderated to $\bar\pi_k(t)$ by clipping to $[\varepsilon_{\rm m},1-\varepsilon_{\rm m}]$ with $\varepsilon_{\rm m}\gg\varepsilon$, so that a correct prediction is not penalized for being more certain than the estimates can confirm.
    Note that the sorted metric in \eqref{eq:profileglrt} keeps the unmoderated $\pi_{g,i}$.
    The resulting per-symbol monitor is
    \begin{align}\label{eq:llrmon}
        \ell_t=\sum_{k=1}^{K}\Big[\hat c_k^{\rm MLD}(t)\ln\frac{\bar\pi_k(t)}{\hat\rho_t}
        +\big(1-\hat c_k^{\rm MLD}(t)\big)\ln\frac{1-\bar\pi_k(t)}{1-\hat\rho_t}\Big].
    \end{align}

    Given $\bar{\bm{\pi}}(t)$ and $\hat\rho_t$, if $\hat c_k^{\rm MLD}(t)$ equals one with probability $q_k$, taking the expectation of \eqref{eq:llrmon} term by term gives
    \begin{align}\label{eq:klmon}
        \mathbb{E}[\ell_t]=\sum_{k=1}^{K}\Big[D\big(q_k\,\big\|\,\hat\rho_t\big)-D\big(q_k\,\big\|\,\bar\pi_k(t)\big)\Big],
    \end{align}
    where $D(q\,\|\,p)=q\ln\frac{q}{p}+(1-q)\ln\frac{1-q}{1-p}$ is the binary Kullback--Leibler divergence.
    The identity is exact because $\hat\rho_t$ is fixed before symbol $t$, and it holds regardless of the correlation across subcarriers.
    \emph{In expectation and in aggregate over the subcarriers, $\ell_t$ is therefore positive exactly when the prediction fits the statistics of the MLD estimates, not necessarily the true positions, better than the rate-only reference.}

    To smooth out the per-symbol fluctuations of $\ell_t$, the gate averages it over past symbols with a discount $\eta\in(0,1)$ as $L_t=\eta L_{t-1}+(1-\eta)\ell_t$, so that a pattern change is not masked by a long favorable past.
    The gate is binary, as shown in Fig.~\ref{fig:overview}: TRACK delivers the bits of $\{\hat{\mathbf{s}}_g^{\rm MAP}\}_{g=1}^{G}$ from \eqref{eq:profileglrt} and FALLBACK those of $\{\hat{\mathbf{s}}_g^{\rm MLD}\}_{g=1}^{G}$ from \eqref{eq:mlddec}.
    The receiver starts in FALLBACK with $L_0=0$ and $\hat\rho_0=0.5$, and we let the gate re-enter TRACK when $L_t>\tau_{\rm r}$ and switch back to FALLBACK when $L_t<\tau_{\rm f}$, with $\tau_{\rm r}>\tau_{\rm f}$ providing hysteresis.
    Prediction continues during FALLBACK, and because the delivered bits and the prediction history are then both prior-free by construction, \emph{the framework in FALLBACK coincides with the baseline MLD exactly}.
    When a pattern change or unseen jamming drives $L_t$ below $\tau_{\rm f}$, the gate falls back, confining the degradation to the transient before it reacts.

    A risk remains during this transient, and even in TRACK an erroneous prior for an individual block can reverse the corresponding decision of the baseline.
    However, the clipping of Sec.~\ref{Sec:Predictor} bounds this influence:
    \begin{align}\label{eq:influence}
        \tilde{\mathcal{L}}\big(\hat{\mathbf{s}}_g^{\rm MLD},\hat J_g^{\rm MLD}\big)
        -\tilde{\mathcal{L}}\big(\hat{\mathbf{s}}_g^{\rm MAP},\hat J_g^{\rm MAP}\big)
        \le d\,\ln\frac{1-\varepsilon}{\varepsilon},
    \end{align}
    where $\tilde{\mathcal{L}}$ is the approximate profile likelihood of \eqref{eq:mlddec} and $d\le N$ is the number of subcarriers on which $\hat{\mathbf{c}}_g^{\rm MLD}$ and $\hat{\mathbf{c}}_g^{\rm MAP}$ differ.
    This follows since every prior log-odds in \eqref{eq:metric} satisfies $|\ln\frac{\pi_{g,i}}{1-\pi_{g,i}}|\le\ln\frac{1-\varepsilon}{\varepsilon}$, so that when \eqref{eq:profileglrt} and \eqref{eq:mlddec} decide differently, the prior advantage of the adopted hypothesis must cover the baseline margin.
    Even a completely erroneous prior can therefore reverse only decisions that the baseline prefers by no more than this bound, and these low-margin reversals are the source of the gain in TRACK and of the transient degradation.
    The bound caps the likelihood margin that the prior can overcome, not the BER itself.

    \section{Simulation Results}\label{Sec:Simul}

    In our simulations, we consider $(p,N,M)=(4,4,4)$ and $K=512$ subcarriers over an i.i.d.\ Rayleigh fading channel with $\mathcal{CN}(0,1)$ coefficients across subcarriers and OFDM symbols.
    The signal-to-noise ratio (SNR), defined as $1/\sigma_w^2$, is set to $20$~dB unless otherwise stated.
    The signal-to-jamming ratio (SJR) is defined as $1/\sigma_z^2$, and $v$ denotes the band speed in subcarriers per OFDM symbol.
    The predictor adopts the ViT-Tiny configuration \cite{DeiT} and processes the history image of $T_W=28$ OFDM symbols in patches of $16$ subcarriers by $7$ OFDM symbols, with each patch token linearly projected back to the probabilities of its own patch.
    The ViT is trained offline on $50{,}000$ input-target window pairs per pattern family: a partial-band family whose band remains stationary, a sweep family whose band moves cyclically at a constant speed, and a V-shape family whose band oscillates between two turning points.
    The band parameters and $\rho\in[0,0.5]$ are randomized per sample, and the training inputs are corrupted by bit flips with asymmetric rates drawn uniformly per sample up to $(0.3,0.15)$ for jammed and unjammed entries, respectively.
    The rate estimate $\hat\rho_t$ is updated with weight $0.1$ on the jamming rate estimated at each OFDM symbol, and the gate parameters are set to $(\varepsilon_{\rm m},\eta,\tau_{\rm f}/K,\tau_{\rm r}/K)=(0.02,\,0.7,\,-0.001,\,0.01)$ by offline replay on held-out detection logs.
    The considered schemes are as follows:
    \begin{itemize}
        \item \textbf{Baseline MLD} \cite{TWC}: the prior-free detector \eqref{eq:mlddec}.
        \item \textbf{Proposed ViT-aided MAP}: the gated detector \eqref{eq:profileglrt}.
        \item \textbf{Genie-aided MLD} \cite{TWC}: MLD with known $\mathbf{c}_g$ and $\sigma_z^2$.
    \end{itemize}
    Note that the proposed ViT-aided MAP takes $3.2\times$ the time of the baseline MLD per window on a single CPU thread.
    With the MLD estimate reused, the overhead comes only from the MAP detection, the ViT prediction, and the gate, which account for $47\%$, $19\%$, and $3\%$ of the total.

    \begin{figure}[!t]
        \vspace{-3mm}
        \centering
        \subfloat[]{\includegraphics[width=0.475\columnwidth]{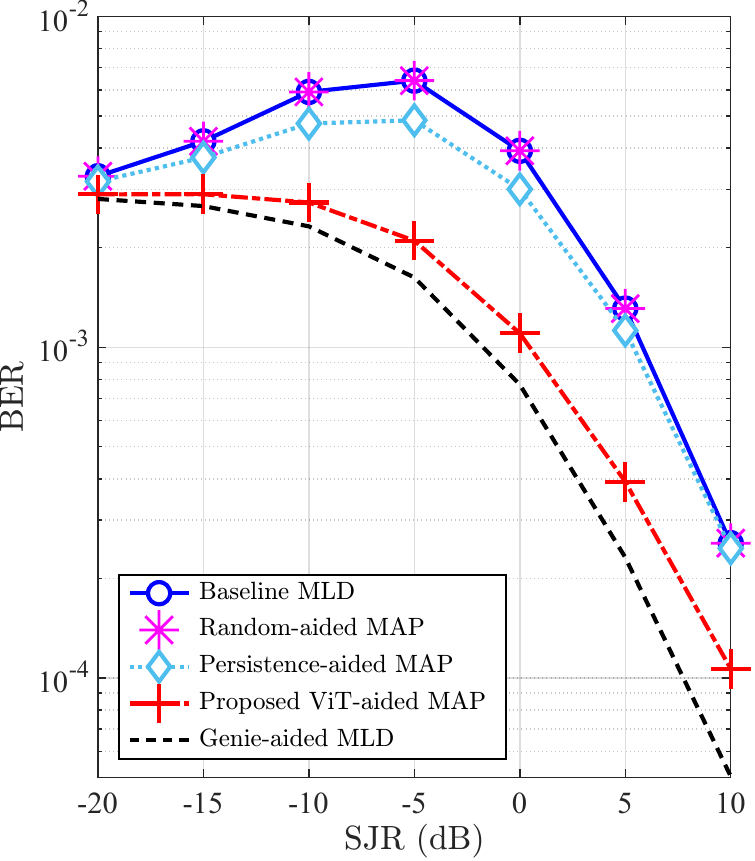}}\hspace{2mm}%
        \subfloat[]{\includegraphics[width=0.475\columnwidth]{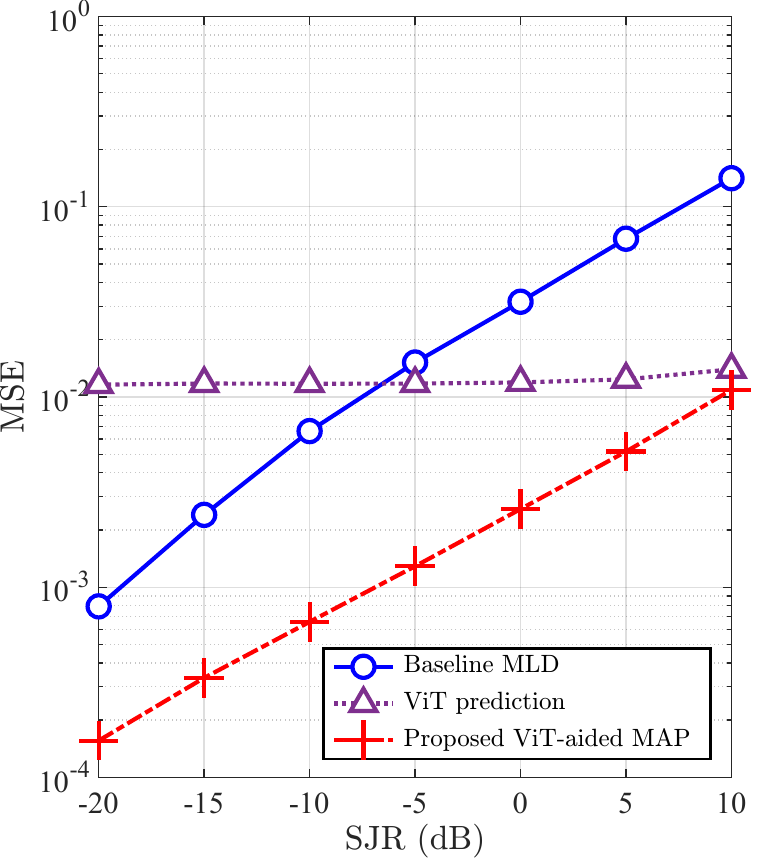}}
        \vspace{-1mm}
        \caption{Performance comparison under V-shape jamming ($\rho=0.5$, $v=16$).
        (a) BER versus SJR.
        (b) MSE of the jamming position estimates and the ViT prediction versus SJR.}
        \label{fig:ber}
        \vspace{-3mm}
    \end{figure}

    In Fig.~\ref{fig:ber}, we first compare the BERs under trained V-shape jamming with $v=16$ and the remaining band parameters randomized per trial.
    The BER of the baseline MLD in Fig.~\ref{fig:ber}(a) rises up to $5.7\times$ that of the genie-aided MLD in the moderate SJR regime.
    This is because the jamming position estimation degrades as the jamming and signal powers become comparable \cite{TWC}, which raises the BER with the SJR until weaker jamming diminishes the impact of the estimation errors.
    In contrast, the proposed framework closes $85$--$90\%$ of the baseline-to-genie BER difference over $-10$ to $5$~dB.
    Fig.~\ref{fig:ber}(b) supports this gain, as the framework attains the lowest mean squared error (MSE) with respect to the true jamming positions at all SJRs.
    This is achieved by combining the received signal with the ViT prediction, whose MSE remains within $0.012$--$0.014$ even as that of the MLD estimates at its input grows with the SJR.
    Replacing the ViT alone with a predictor that repeats the preceding window's MLD estimates, the persistence-aided MAP closes only $17$--$33\%$ of this difference over $-10$ to $5$~dB, as the replayed window lags the oscillating band.
    The random-aided MAP, which draws a random forecast per window, remains in FALLBACK and coincides with the baseline at all SJRs.
    Note that the framework still closes at least $79\%$ of the BER difference at SNRs of $15$ and $10$~dB for SJRs up to $5$ and $-5$~dB, respectively.
    Beyond these SJRs, the gate also falls back, as the MLD estimates become too erroneous to confirm the prediction.

\begin{figure}[!t]
        \vspace{-3mm}
        \centering
        \includegraphics[width=0.77\columnwidth]{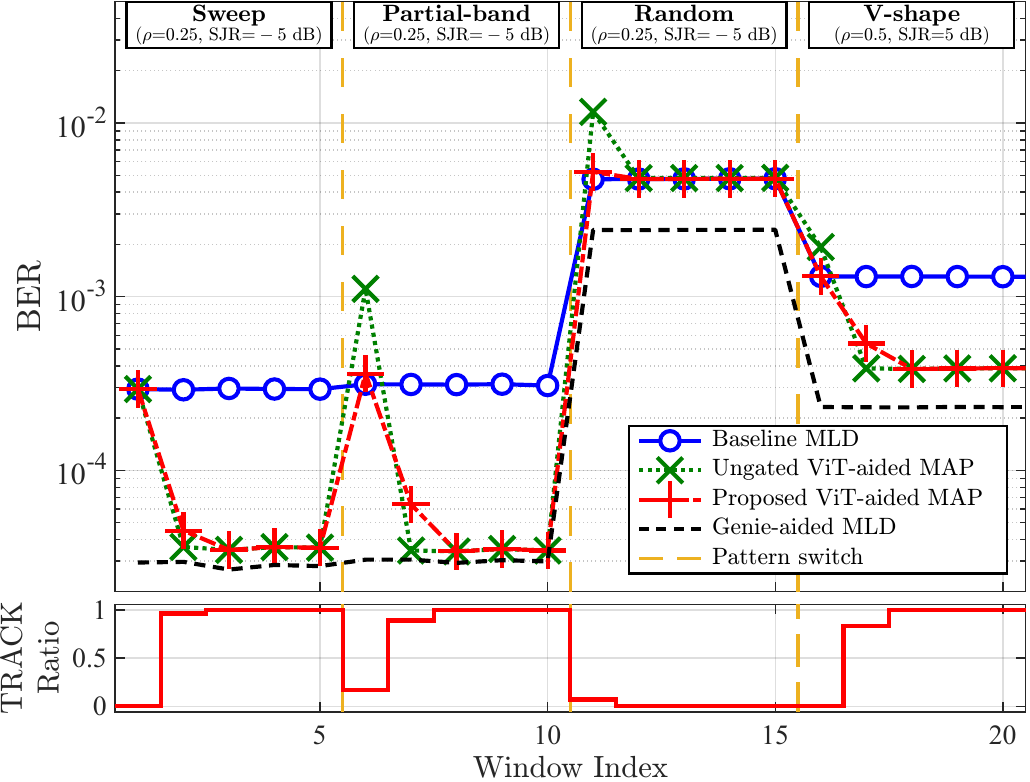}
        \vspace{-2mm}
        \caption{Per-window BER and the TRACK ratio of the proposed framework under dynamic pattern switches every five windows, with the per-segment jamming rate and SJR annotated in the figure.}
        \label{fig:timeline}
        \vspace{-3mm}
    \end{figure}

    In Fig.~\ref{fig:timeline}, we consider dynamic pattern switches every five windows, where the random pattern redraws the jammed subcarriers at every OFDM symbol and the moving bands are set as in Fig.~\ref{fig:ber}.
    For each window, we report the BER and the TRACK ratio, i.e., the fraction of OFDM symbols delivered in TRACK.
    We additionally consider the ungated ViT-aided MAP, the proposed framework with the reliability gate removed.
    As shown in Fig.~\ref{fig:timeline}, the gate settles in TRACK under the trained patterns, so that the proposed framework closes at least $86\%$ of the baseline-to-genie difference.
    Under random jamming, unseen in ViT training and structureless, the gate instead remains in FALLBACK, where the BER coincides with the baseline exactly.
    At each pattern switch, where the prior predicted from the previous pattern becomes erroneous, the proposed framework exceeds the baseline by at most $15\%$ in the boundary window, since the gate falls back in most trials within two symbols.
    In contrast, the ungated ViT-aided MAP reaches up to $3.5\times$ the baseline BER in the same window, which demonstrates the necessity and effectiveness of the gate.
    Once the first window of a new trained pattern fills the history, the gate enters TRACK within five symbols, the earliest the once-per-window prediction can respond, regardless of whether only the pattern or also the jamming rate and SJR change at the switch.
    Note that when the switch occurs within a window, the gate falls back as fast as at a window boundary, and the entry into TRACK takes at most one more window.

    \section{Conclusion}\label{Sec:Con}

    In this letter, we have proposed a jamming prediction-aided MAP detection framework for an anti-jamming OFDM system.
    A ViT predicts the jamming probabilities of the upcoming window from the history image, the prediction serves as a prior for the MAP detection, and a reliability gate evaluates the prediction quality and adaptively selects the detector at each OFDM symbol.
    Simulations have shown that the framework closes most of the baseline-to-genie BER difference in the moderate SJR regime under trained jamming patterns, and settles at the baseline MLD whenever the prediction is deemed unreliable, even across dynamic pattern changes.

    \bibliographystyle{IEEEtran}
    \bibliography{Reference}

\begin{thebibliography}{10}
\providecommand{\url}[1]{#1}
\csname url@samestyle\endcsname
\providecommand{\newblock}{\relax}
\providecommand{\bibinfo}[2]{#2}
\providecommand{\BIBentrySTDinterwordspacing}{\spaceskip=0pt\relax}
\providecommand{\BIBentryALTinterwordstretchfactor}{4}
\providecommand{\BIBentryALTinterwordspacing}{\spaceskip=\fontdimen2\font plus
\BIBentryALTinterwordstretchfactor\fontdimen3\font minus
  \fontdimen4\font\relax}
\providecommand{\BIBforeignlanguage}[2]{{%
\expandafter\ifx\csname l@#1\endcsname\relax
\typeout{** WARNING: IEEEtran.bst: No hyphenation pattern has been}%
\typeout{** loaded for the language `#1'. Using the pattern for}%
\typeout{** the default language instead.}%
\else
\language=\csname l@#1\endcsname
\fi
#2}}
\providecommand{\BIBdecl}{\relax}
\BIBdecl

\bibitem{Survey2}
H.~Pirayesh and H.~Zeng, ``Jamming attacks and anti-jamming strategies in
  wireless networks: A comprehensive survey,'' \emph{IEEE Commun. Surveys
  Tuts.}, vol.~24, no.~2, pp. 767--809, 2022.

\bibitem{TS38214}
\emph{{NR}; Physical Layer Procedures for Data}, document TS 38.214, V18.2.0,
  3GPP, 2024.

\bibitem{TR33809}
\emph{Study on {5G} Security Enhancements Against False Base Stations ({FBS})},
  document TR 33.809, V18.1.0, 3GPP, 2023.

\bibitem{Skokowski2024}
P.~Skokowski \emph{et~al.}, ``Practical trial for low-energy effective jamming
  on private networks with {5G-NR} and {NB-IoT} radio interfaces,'' \emph{IEEE
  Access}, vol.~12, pp. 51\,523--51\,535, 2024.

\bibitem{TWC}
J.~Yun, J.~Park, and Y.-S. Jeon, ``Anti-jamming modulation for {OFDM} systems
  under jamming attacks,'' \emph{IEEE Trans. Wireless Commun.}, vol.~25, pp.
  26\,502--26\,517, 2026.

\bibitem{JamPred}
Z.~Su \emph{et~al.}, ``End-to-end multi-domain and multi-step jamming
  prediction in wireless communications,'' \emph{Electron. Lett.}, vol.~57,
  no.~9, pp. 378--380, 2021.

\bibitem{RNN}
A.~Pourranjbar \emph{et~al.}, ``Recurrent-neural-network-based anti-jamming
  framework for defense against multiple jamming policies,'' \emph{IEEE
  Internet Things J.}, vol.~10, no.~10, pp. 8799--8811, 2023.

\bibitem{ViT}
A.~Dosovitskiy \emph{et~al.}, ``An image is worth 16x16 words: Transformers for
  image recognition at scale,'' in \emph{Proc. Int. Conf. Learn. Represent.
  (ICLR)}, 2021.

\bibitem{Platt}
J.~C. Platt, ``Probabilistic outputs for support vector machines and
  comparisons to regularized likelihood methods,'' in \emph{Advances in Large
  Margin Classifiers}.\hskip 1em plus 0.5em minus 0.4em\relax Cambridge, MA,
  USA: MIT Press, 1999.

\bibitem{SmartJammer}
G.~Marti \emph{et~al.}, ``Mitigating smart jammers in multi-user {MIMO},''
  \emph{IEEE Trans. Signal Process.}, vol.~71, pp. 756--771, 2023.

\bibitem{DeiT}
H.~Touvron \emph{et~al.}, ``Training data-efficient image transformers \&
  distillation through attention,'' in \emph{Proc. Int. Conf. Mach. Learn.
  (ICML)}, 2021.

\end{thebibliography}

\end{document}